# Dual curvilinear optical vortex beams with customized phase profiles

Ruijin Wang , Peng Zhou, Danping Cheng, Yida Song and Xionggui Tang*

*Department of Physics, Key Laboratory of Low Dimensional Quantum Structures and Quantum Control of Ministry of Education, Hunan Normal University, Changsha, 410081, P.R. China*

**Abstract:** Conventional optical vortex beams are primarily suited to the manipulation of high-refractive-index particles, since their gradient force drives particles toward intensity maxima. For low-refractive-index (LRI) particles, however, this force is reversed, and the bright ring becomes a repulsive barrier rather than a trapping potential. Here, we propose and experimentally demonstrate dual curvilinear optical vortex beams with customized phase profiles for LRI particle manipulation. Two bright curves with tunable separation enclose an arbitrarily shaped dark channel, while the phase along each orbit is independently engineered. A modified discrete inverse Fourier-transform holographic encoding algorithm incorporating a random-phase modulation factor is employed to generate the phase-only holograms, and an intensity pre-compensation strategy is introduced to correct distortions induced by nonlinear phase gradients. Simulations and experiments confirm that the generated intensity distributions and phase profiles agree well with the designed targets. The proposed beams provide a versatile platform for trapping, transporting, routing, and sorting LRI particles, and can be extended to multi-curve configurations with customizable intensity profiles, offering promising applications in microfluidics, drug delivery, and cell biology.

## 1. Introduction

Optical vortex beams (OVBs) are structured light fields that carry orbital angular momentum (OAM) and exhibit a helical wavefront. The notion entered optics in 1989, when Coullet P. et al., inspired by vortices in fluids, pointed out that a wavefield can host phase singularities around which the phase circulates[1]. A decisive step was taken in 1992 by Allen L. et al., who showed that any beam containing an $\exp(il\theta)$ phase factor carries an OAM of $l\hbar$ per photon, with $l$ being the topological charge (TC)[2]. Since then the vortex family has expanded continuously, from Laguerre–Gaussian and higher-order Bessel modes to fractional, annular and open vortex beams, which are typically generated by static spiral phase plates, metasurfaces, or spatial light modulators (SLMs)[3~7]. A particularly influential milestone was the perfect optical vortex (POV) proposed by Ostrovsky A. S. et al. in 2013, whose ring radius is decoupled from the TC, so that beams carrying very different OAM can be produced with an identical transverse size[8]. Together with the ability to reshape the transverse intensity into rings, ellipses, polygons and arbitrary curves, these advances have made OVBs versatile tools in optical communications, super-resolution imaging, quantum information, and, most relevant here, optical micromanipulation[9~12]. In optical manipulation, however, vortex beams have so far been exploited almost exclusively for high-refractive-index (HRI) particles, whose refractive index exceeds that of the surrounding medium. For such particles the gradient force points towards the intensity maxima, so that the bright ring of a vortex beam, or its focal spot, acts as a three-dimensional potential well. The situation is reversed for low-refractive-index (LRI) particles, for which the polarizability is negative with respect to the medium[13]. The gradient force then changes sign and expels the particle from the bright region, and the very beam that traps an HRI bead becomes a repulsive obstacle for an LRI one. It is this force reversal, not a lack of research attention, that confines conventional vortex tweezers primarily to HRI particle manipulation. LRI particles, despite their significance in drug delivery, microreactor technology and cell biology, cannot be readily trapped by structured light. This limitation motivates the development of light fields whose intensity profiles are intentionally inverted compared with standard vortex beams.

* Corresponding author. E-mail address: tangxg@hunnu.edu.cn (Xionggui Tang).

The manipulation of LRI particles therefore imposes qualitatively different requirements on the light field. Instead of a bright core, one needs a dark region of low intensity enclosed by a sufficiently high and steep bright barrier, so that the reversed gradient force pushes the particle into the dark region and holds it there. In the past several decades, a variety of dark optical traps have been realized[14~18]. The dark core of a Gaussian vortex beam, the dark annulus between adjacent bright rings of a higher-order Bessel beam and the central hole of a quasi-POV were first employed to capture and rotate LRI particles. Later, double-ring POVs were used to provide a closed dark channel between two closely spaced bright rings. Recently, curvilinear structured beams have extended the dark region from circles to arbitrary open curves, which forms a dark channel between two curves of identical shape[19,20]. However, these demonstrations still suffer from severe limitations. For instance, they are mainly aimed at relatively large spherical particles, typically several micrometres in diameter, but it can’t be used for trapping smaller particles or objects of other shapes such as rods, and dumb bells. Additionally, the generated beams are typically employed to trap or rotate particles, whereas functions such as controllable positioning and transport along a prescribed path, are difficult to be achieved. These bottlenecks hinder the advancement of LRI particle manipulation and highlight the demand for novel structured beams. Specifically, dual curvilinear vortex beams with customized phase profiles, which form arbitrarily shaped dark channels bounded by two independently phase-engineered curved bright filaments with tunable spacing, are highly desirable.

In this work, we address this need by developing dual curvilinear optical vortex beams with customized phase profiles. Remarkably, not only the dark region can be variable, which determines the trajectory along which a particle is confined, transported or routed, but the phase along the barrier can be tailored, because the phase gradient along the trajectory provides the driving force. To design the corresponding holograms, we adopt a modified inverse Fourier transform in which a random phase modulation factor is introduced. Then, We examine, numerically and experimentally, how the resulting beams behave. It finds that simulated results agree well with experimental ones. These beams are very helpful for expanding the toolkit of optical manipulation of low-refractive-index particles.

## 2. Method

Here, the holograms for creating dual curvilinear optical vortex beams with customized phase profiles are designed by a modified discrete inverse Fourier-transform holographic encoding algorithm[21,22]. Since commercial phase-only spatial light modulators (SLMs) can’t encode full complex amplitude directly, superposition of multiple plane-wave components will induce severe crosstalk and amplitude distortion. To address this issue, a random-phase modulation factor $exp(j\phi)$ is introduced into the transform kernel. The complex hologram field is calculated by:

$$H(m,n) = c' \sum_k \sum_s E(k,s) exp\left[ j\frac{2\pi}{\lambda f}(km\Delta x_o \Delta x_i + sn\Delta y_o \Delta y_i) + \mathrm{j\phi} \right] \tag{1}$$

where $c'$ is a constant; $E(k,s)$ is the predefined target complex light-field at the focal output plane; $\lambda$ denotes laser wavelength, and $f$ is the focal length of the objective lens. $\Delta x_o$, $\Delta y_o$ and $\Delta x_i$, $\Delta y_i$ represent pixel sizes of output focal plane and SLM input plane, respectively. The random phase term is defined as $\phi = t_n \cdot rand$, where modulation depth $t_n \in [0,2\pi]$, and *rand* generates random numbers ranging from 0 to 1. The pure-phase hologram for SLM loading is extracted via phase-angle operation:

$$P(m,n) = arg[H(m,n)] \tag{2}$$

The target light-field $E(k, s)$ is constructed from two congruent curvilinear bright filaments with tunable separation, which encloses a dark channel of arbitrary shape for confining low-refractive-index particles. Each curve can be assigned an independent phase profile. For these customized non-linear phase distributions, local phase gradients vary along curvilinear trajectories. According to geometric optics, steep spatial phase gradients could deflect partial wave components away from the ideal target contour, resulting in intensity distortion of reconstructed vortex beams. Such distortion degrades optical potential-well depth and gradient-force distribution, which have negative affects on optical manipulation performance.

To address this issue, therefore, an intensity pre-compensation strategy is adopted for distortion correction. We first evaluate the intensity discrepancy $\Delta = \mathrm{I}_{\mathrm{desired}} - \mathrm{I}_{\mathrm{distorted}}$ between ideal target intensity and simulated distorted intensity. The corrected target complex amplitude is expressed as

$$I_{corrected} = I_{desired} + a + b\Delta + c\Delta^2 \tag{3}$$

where a, b, c are optimized correction coefficients. The compensated $I_{corrected}$ replaces the original target field and feeds into the above hologram-computing workflow.

In experiments, the calculated phase-only computer-generated hologram (CGH) is uploaded to a reflective phase-type SLM. A collimated laser beam illuminates the SLM, and the objective lens performs Fourier transformation to reconstruct the desired dual curvilinear optical vortex beams at its focal plane. A common-path interferometric technique is employed to measure the phase profiles of generated beams[23].

# 3. Results

## 3.1 Numerical simulation of beams

We simulate dual curvilinear optical vortex beams produced by the designed holograms, in which the operation wavelength is 532 nm. First, we shows four dual curvilinear beams whose inner and outer curves both carry a topological charge of $l = 5$ and a linear phase profile, with the curves being circular, elliptical, square and pentagram-shaped, respectively, as given in Fig. 1. In all four cases the intensity is distributed uniformly along curve orbit, and the enclosed dark channel demonstrates the prescribed geometry without interruption. In addition, Since the phase varies linearly along each curve, the phase gradient is nearly constant, so a trapped low-refractive-index particle would experience a steady driving force and travels at an approximately uniform speed along the closed orbit. Importantly, the width of the dark channel, determined here by the separation of the two curves, is adjustable, as shown in Fig.2, which are very useful for optically manipulating particles with different diameters.

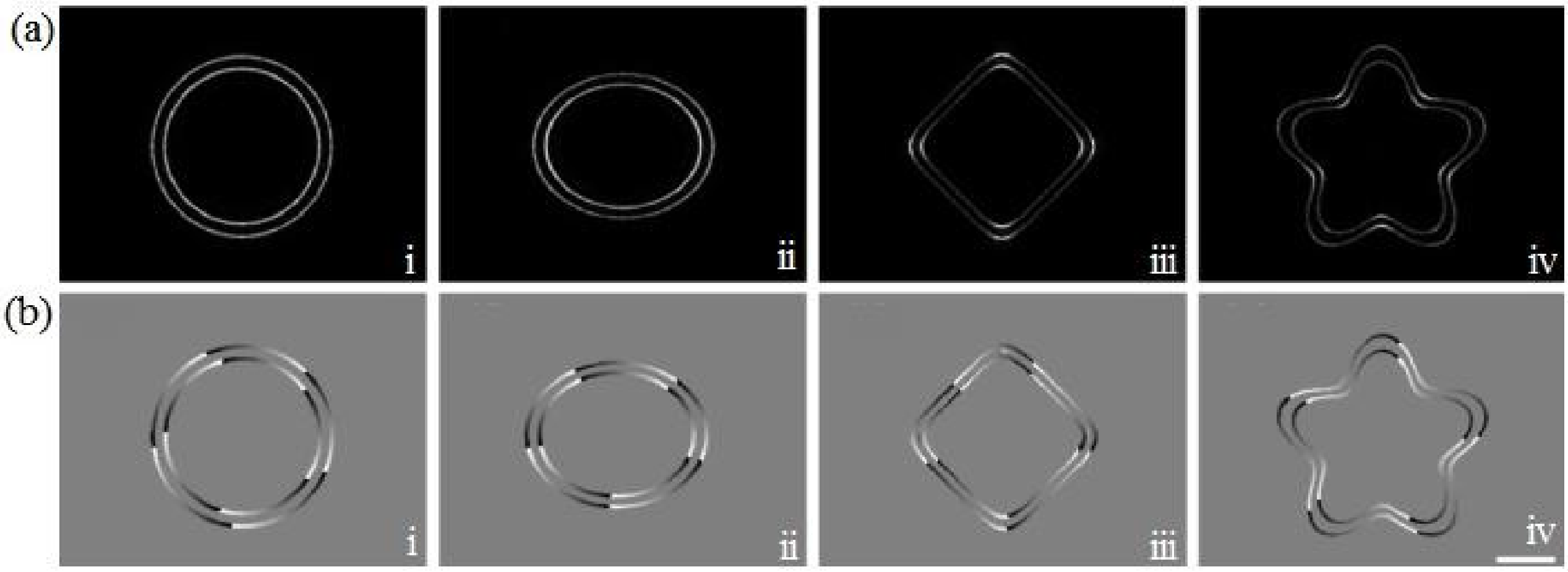

Fig.1 The simulated results of dual curvilinear optical vortex beams with linear phase profiles, (a) the intensity distribution, (b) the phase profiles. Note that panels i-iii correspond to the circular, elliptical, square and pentagram-shaped dual curve, respectively. Note that and scale bar is 10 μm.

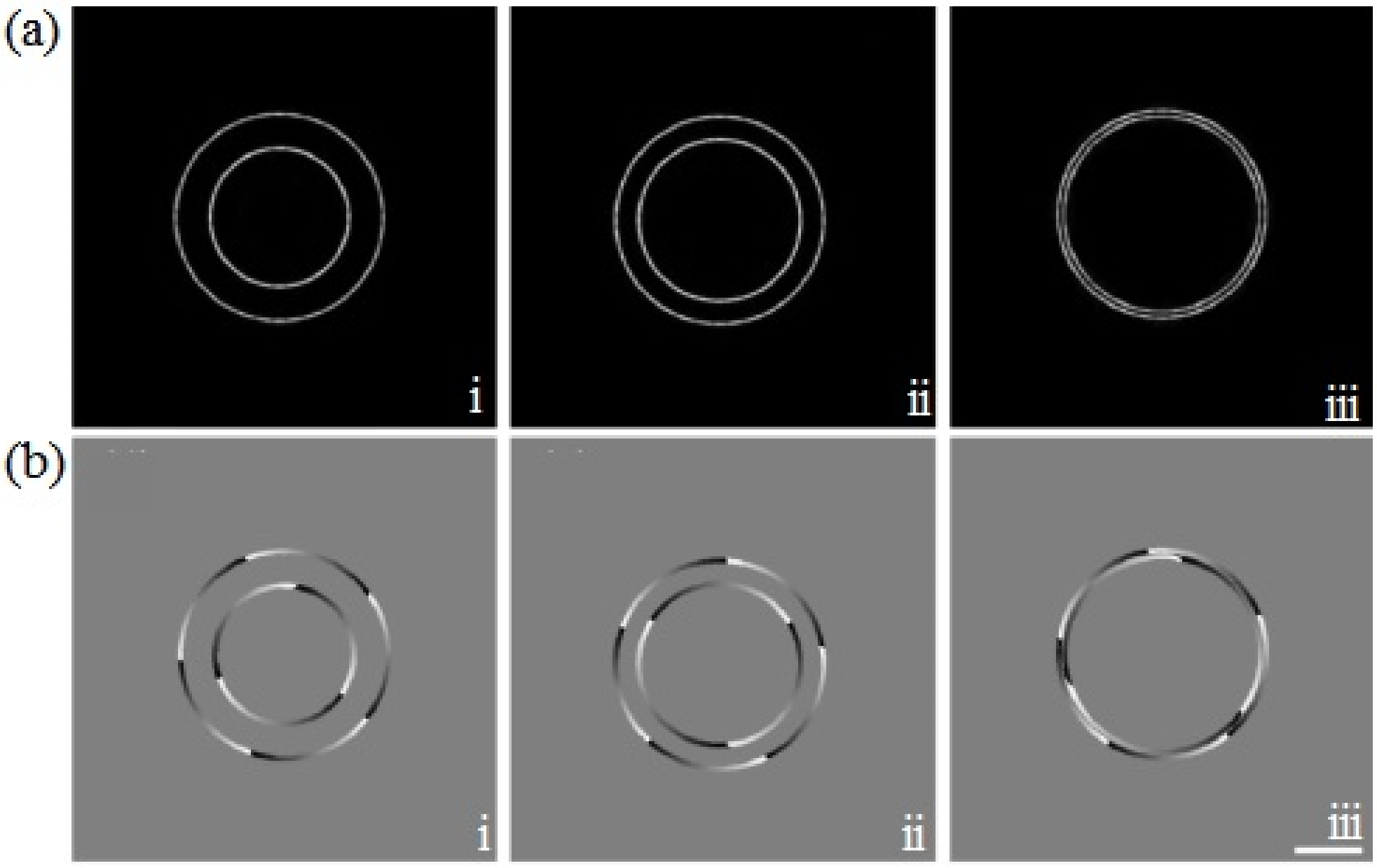

Fig.2 The simulated circular dual curvilinear optical vortex beams with different gap distance, (a) the intensity distribution, (b) the linear phase profiles. Note that panels i-iii correspond to different gap distance with 8 μm, 5 μm, 2 μm, respectively. Note that and scale bar is 10 μm.

Then, the dual curvilinear optical vortex beams with nonlinear phase profiles are numerically simulated by using the corresponding designed holograms, as depicted in Fig. 3. In this case, the intensity distribution remains uniform. Differently, the local phase gradient now varies continuously, so the driving force is position-dependent, which are highly desirable for controllable particle acceleration in optical manipulation. As noted above, nonlinear phase distributions can introduce distortions in the intensity profile, which may be effectively reduced via pre-correction. A comparison of Fig. 1 and Fig. 3 reveals negligible intensity discrepancies, confirming successful compensation of the phase-induced distortion.

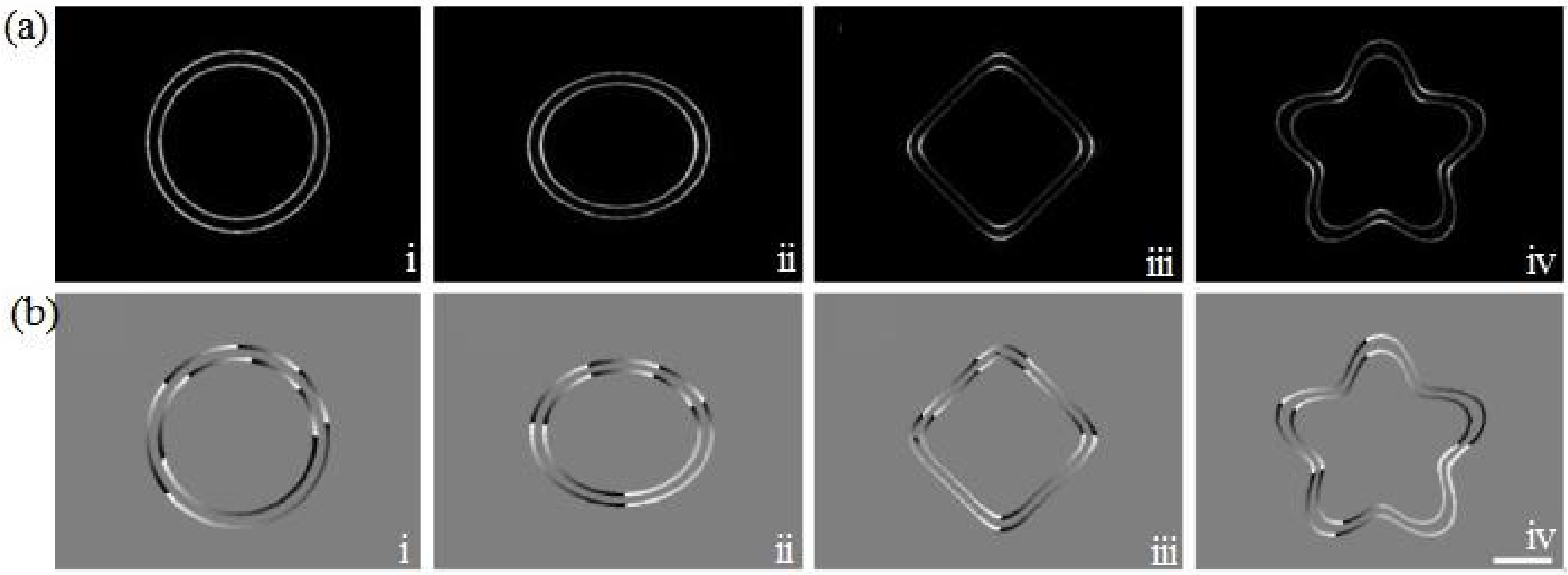

Fig.3 The simulated results of dual curvilinear optical vortex beams with nonlinear phase profiles, (a) the intensity distribution, (b) the phase profiles. Note that panels i-iii correspond to the circular, elliptical, square and pentagram-shaped dual curve, respectively. Note that and scale bar is 10 μm.

In the following, the circular double rings with different symmetric potential wells by using symmetric phase profiles are simulated, which can be used for achieving controlled positioning and transport of low-refractive-index particles along a prescribed path. The numerical results are shown in Fig. 4, which gives three different potential well depth. The simulated results demonstrate that the intensity distribution are approximately uniform, and the phase profiles are well symmetric, which meets with our desired target.

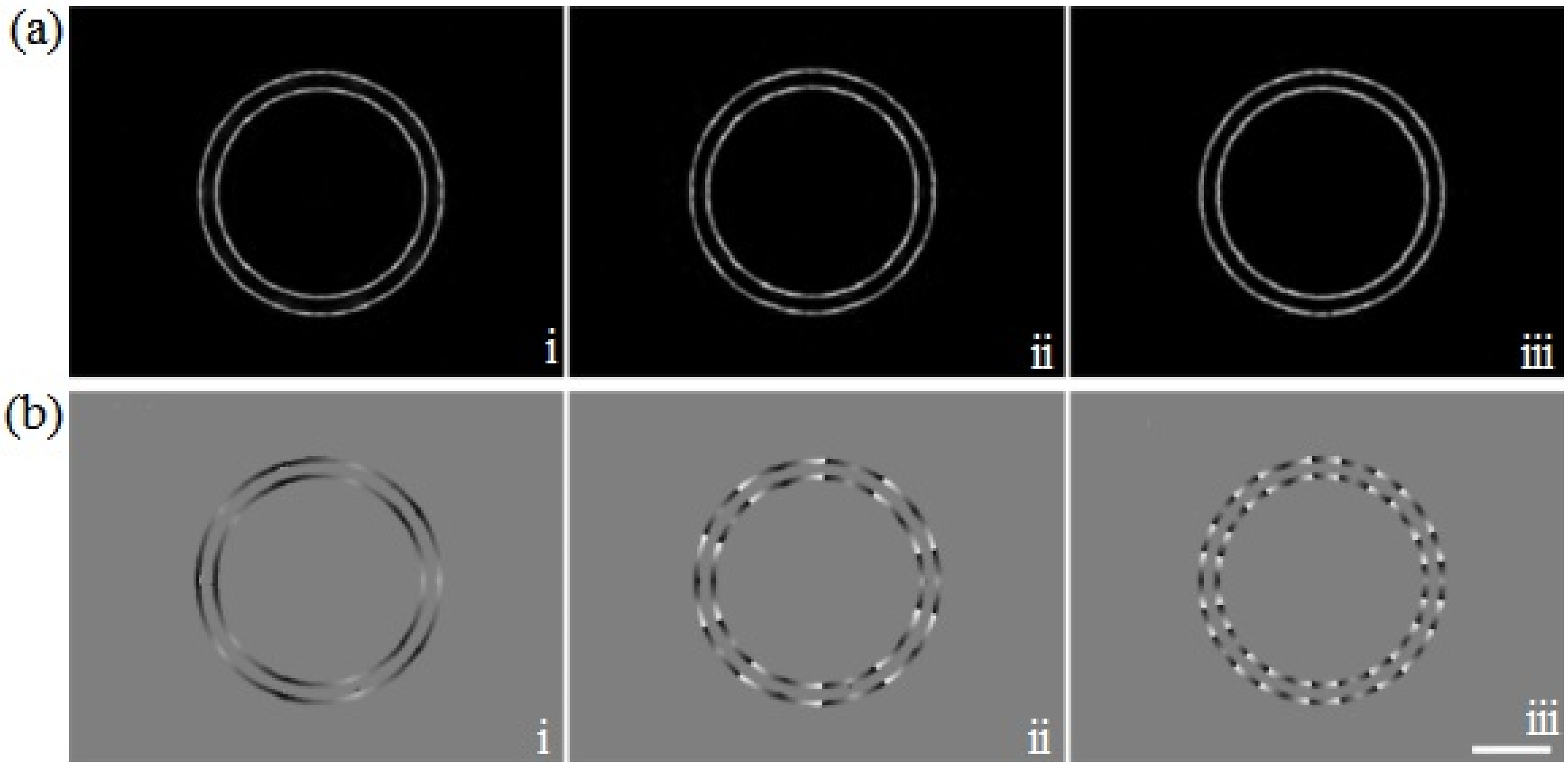

Fig.4 The simulated results of dual curvilinear optical vortex beams with symmetric phase profiles, (a) the intensity distribution, (b) the phase profiles. Note that panels i-iii correspond to different phase gradient. Note that and scale bar is 10 μm.

## 3.2 Experimental generation of the beams

The holograms were addressed to a reflective phase-only SLM ($1920 \times 1080$ pixels, 6.4 μm pixel pitch), and illuminated by a collimated laser with wavelength of 532 nm. The optical patterns in the back focal plane of the Fourier lens are imaged onto a CCD camera. Fig. 5 shows the experimentally generated linear-phase beams: the circular, elliptical, square and pentagram dual curve. It finds that the the measured intensity distribution are in agreement with the simulated ones in Fig. 1 (a). In addition, the optical patterns of beams with nonlinear phase profiles agree with their corresponding simulated patterns. It needs to mention that these experimental results are also similar to the ones shown in Fig.5, because all of their target intensity are designed to be uniform. Based on consideration of paper length, these optical intensity patterns are not given here.

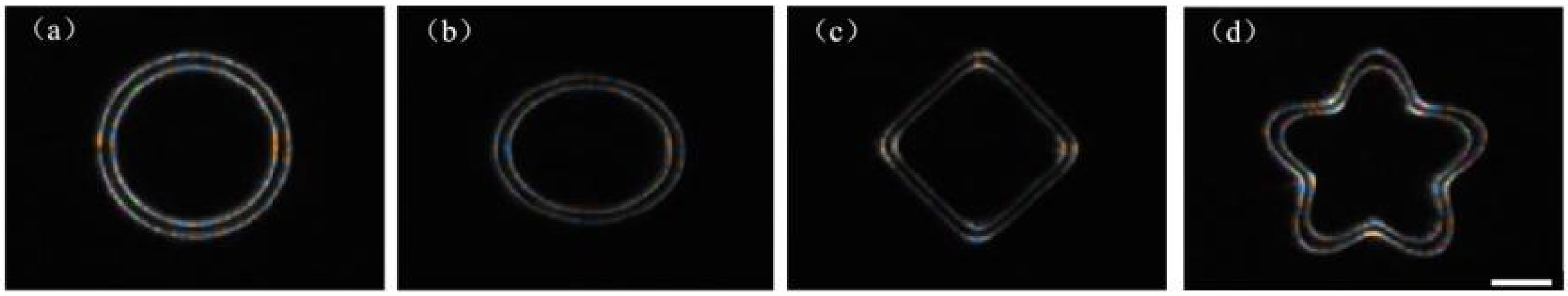

Fig.5 The measured intensity distribution of dual curvilinear optical vortex beams, Note that (a-d) to the circular, elliptical, square and pentagram-shaped dual curve, respectively. Note that and scale bar is 10 μm.

In the following, the phase profiles of beams was measured by common-path interferometry combined with four-step phase shifting, as given in Fig. 6. For brevity, only representative phase-measurement results are presented here. For comparison, the simulated and measured results are presented in Figs. 6(a) and 6(b), respectively. As shown, the measured phase profiles are in good agreement with the simulated ones. Accordingly, this demonstrates the feasibility of the proposed method for generating dual curvilinear optical vortex beams.

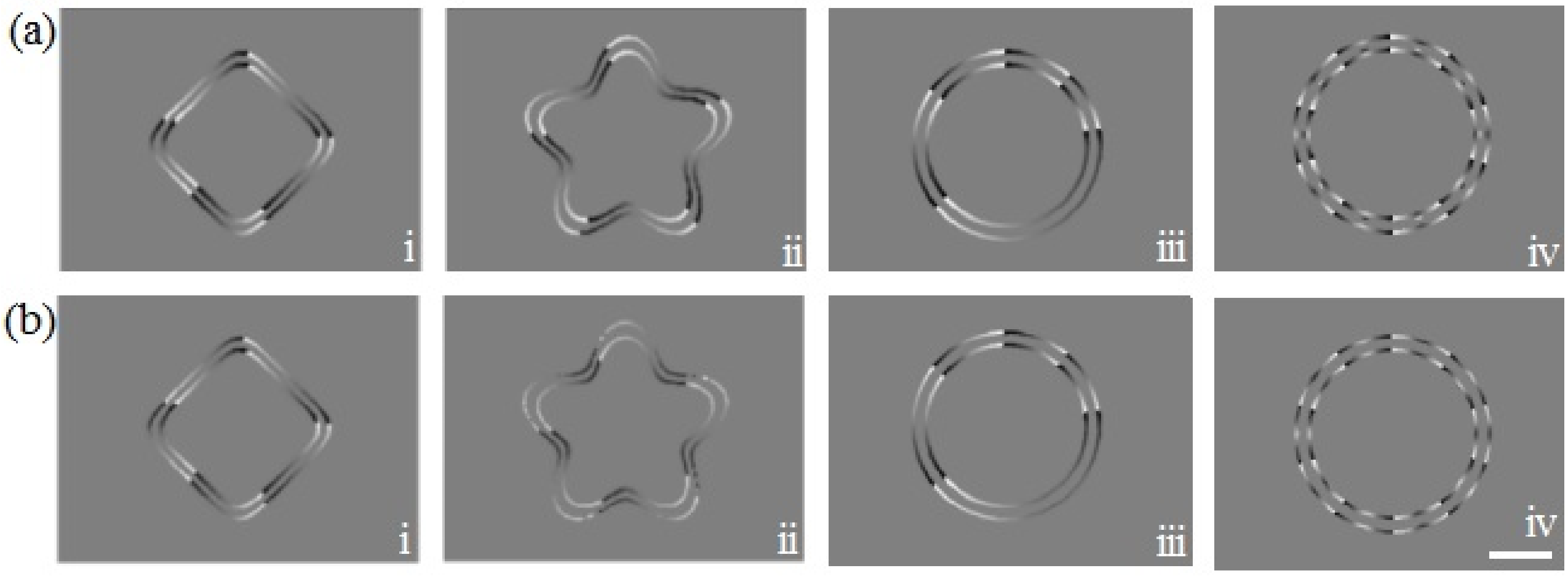

Fig.6 The phase profiles of dual curvilinear optical vortex beams, (a) the simulated results, (b) the measured results. Note that panels i-iv correspond to different curve with different phase profiles. Note that and scale bar is 10 μm.

## 4. Conclusions

We have proposed and experimentally demonstrated dual curvilinear optical vortex beams with customized phase profiles for the manipulation of low-refractive-index particles. By combining a modified discrete inverse Fourier-transform holographic encoding algorithm with an intensity pre-compensation strategy, optical vortex beam having dual curve with arbitrary shape and tunable separation can be created, while the phase along each filament is independently tailored. The simulated results agree well with the experimental measurements, confirming that the generated intensity distributions and phase profiles match the designed targets. The proposed beams provide a versatile platform for trapping, transporting, routing, and sorting low-refractive-index particles, with potential applications in microfluidics, drug delivery, and cell biology. Moreover, this approach is not restricted to dual-curve configurations and can be extended to multi-curve vortex beams, whose intensity profiles can be tailored to specific requirements.